\documentclass[pdflatex,sn-mathphys-num]{sn-jnl}

\usepackage{graphicx}%
\usepackage{multirow}%
\usepackage{amsmath,amssymb,amsfonts}%
\usepackage{amsthm}%
\usepackage{mathrsfs}%
\usepackage[title]{appendix}%
\usepackage{xcolor}%
\usepackage{textcomp}%
\usepackage{manyfoot}%
\usepackage{booktabs}%
\usepackage{algorithm}%
\usepackage{algorithmicx}%
\usepackage{algpseudocode}%
\usepackage{listings}%
\usepackage{siunitx} 

\theoremstyle{thmstyleone}%
\theoremstyle{thmstyletwo}%

\theoremstyle{thmstylethree}%

\begin{document}

\title{Transfer-printed suspended nanophotonic devices on optical fibre-tips}

\author*[1]{\fnm{Elise A. B.} \sur{Burns}}\email{elise.burns@strath.ac.uk}
\author[1]{\fnm{Sean P.} \sur{Bommer}}
\author[1]{\fnm{Jack A.} \sur{Smith}}
\author[1]{\fnm{Benoit} \sur{Guilhabert}}
\author[2]{\fnm{Christopher} \sur{Panuski}}
\author[2]{\fnm{Dirk} \sur{Englund}}
\author*[1]{\fnm{Michael J.} \sur{Strain}}\email{michael.strain@strath.ac.uk}

\affil[1]{\orgdiv{Institute of Photonics, Dept. of Physics}, \orgname{University of Strathclyde}, \orgaddress{\street{99 George Street}, \city{Glasgow, G1 1RD}, \country{UK}}}

\affil[2]{\orgdiv{Research Laboratory of Electronics}, \orgname{MIT}, \country{USA}}


\abstract{Integrating nanophotonic devices directly onto optical fibre facets enables compact probes for sensing and measurement in challenging environments, but preserving the performance of suspended high-index photonic structures on fibre remains difficult. Here we demonstrate transfer-print integration of suspended silicon photonic crystal cavities onto optical fibre-tips using a membrane scaffold architecture that maintains air cladding above and below the cavity. The resulting devices exhibit quality factors exceeding $2\times10^5$ following fibre integration and can be interrogated directly through the fibre. Using these cavities as fibre-coupled photonic thermometers, we demonstrate thermo-optic responsivities of up to $98\,pm/K$ and a noise-equivalent temperature (NET) of $10^{-4}\,\mathrm{K}/\sqrt{\mathrm{Hz}}$, demonstrating the combination of high responsivity and high-precision temperature readout enabled by the fibre-integrated resonant cavity.  Spatially resolved thermal mapping of micro-heater structures is demonstrated in scanning acquisition mode. Integration of multiple cavities onto a multi-core fibre further enables parallel sampling of thermal fields through independently addressed sensing elements. Our approach combines the performance of suspended nanophotonic resonators with the deployability of optical fibre probes, providing a route towards compact fibre-coupled sensor arrays and remote photonic measurement systems.}


\maketitle


Beyond its major role in the telecommunications industry, optical fibre has proven to be an excellent platform for remote and distributed sensing \cite{Culshaw2004}.  By using optical sensor heads and optical signals to connect point sensors with remote interrogation equipment, fibre optics overcome limitations associated with loss, multiplexing and electromagnetic interference in electrical connections across a wide range of application spaces. In-line fibre sensing has been achieved using Bragg grating structures incorporated directly into the fibre core \cite{Hill1997FBG} or by tapering the fibre down to diameters of a few micrometers to enable evanescent field sensing via the overlap of the propagating optical mode and the environment \cite{Tong2010MNF}.  Furthermore,  advances in micro-fabrication techniques have enabled a new class of fibre-coupled devices with optical elements directly integrated with the cleaved fibre facet \cite{Consales2012,Vaiano2017}.  Direct integration of lenses and transformation optics via two-photon polymerisation lithography has enabled beam shaping and steering from a fibre-tip, imaging through fibre and even direct chip-fibre coupling \cite{Dietrich2018}.  By functionalising sensor heads on fibre-tips with bio-active thin films \cite{Rakhimbekova2023} or nanophotonic surfaces \cite{Principe2025MetaTips} `Lab-on-fibre' technology has allowed the direct sensing of the fibre-tip environment with enhanced specificity across a wide range of sensing modalities.  Recent advances in the integration of semiconductor devices onto fibre-tips have combined the benefits of fibre probes with those of high-refractive-index integrated photonic devices.  By using semiconductor photonic crystal cavities (PhCCs) transferred directly to the fibre-tip \cite{Shambat2011FiberTipPhCC,Shambat2012FiberTipNanoparticleSensor,Picelli2020ScalableWaferToFiber}, local temperature and refractive index sensing can be carried out.  By incorporating multi-layer devices, pressure sensing can be achieved through opto-mechanical sensing effects \cite{Hendriks2024NanoOptomechanical}.  One major benefit of fibre facet coupling is that optical signals can be coupled to pre-attached devices for deployment in challenging environments including cryostats, without the need for in-situ alignment stages.  This is particularly useful for optical addressing of single photon emitters and photon-spin coupled systems.

In most cases, the bonding of semiconductor devices to the fibre-tip is achieved through physical contact of the two materials.  Although this provides mechanical stability and can be achieved with high spatial precision, it also means that the glass surface of the optical fibre provides a lower limit to the modal confinement that can be achieved in the semiconductor devices.  In the case of photonic crystal cavities in high index materials for example, this has enabled modest Q-factors in the $10^2-10^3$ range\cite{Shambat2012FiberTipNanoparticleSensor,Picelli2020ScalableWaferToFiber,Hendriks2023HighQVFiberTip,Park2011HighTemperatureFiberTip,FioreMuliCore2025}.  In planar photonic devices, suspended waveguide and photonic crystal cavity designs are well established, making use of air upper- and lower-cladding designs to provide high optical confinement to the semiconductor material, and therefore access to strong light localisation and mode control.  Recent hybrid and heterogeneous integration techniques have been developed that allow for the optical coupling of such membrane optical devices with non-native photonic integrated circuits, whilst maintaining their high-confinement properties.  In particular transfer printing methods have been demonstrated with ultra-high placement precision \cite{McPhillimy2020AbsoluteAccuracy}, while allowing for the incorporation of air-gaps in vertically integrated device stacks \cite{Bommer2025}.

Beyond point temperature sensing, spatially resolved thermal measurement at the micrometre scale is a useful tool for the characterisation of microelectronic devices, photonic integrated circuits, micro-electromechanical systems and microfluidic platforms, where localised heat generation and transport strongly influence device performance. Existing approaches include infrared thermography \cite{Christofferson2001ThermalIR}, Raman thermometry \cite{Kuball2016} and scanning thermal microscopy\cite{Gomes2015}. Infrared imaging provides non-contact operation and wide field-of-view measurements but is fundamentally constrained in spatial resolution by thermal wavelengths and imaging optics. Raman-based techniques can achieve sub-micrometre spatial resolution but often require relatively complex optical instrumentation and long acquisition times. Scanning thermal probe techniques can provide high spatial resolution but generally require specialised scanning probe systems and direct mechanical interaction with the sample.  Very high spatial resolution can also be achieved using thin-film phase-change thermometers deposited directly onto the device surface, with thermal mapping demonstrated at resolutions down to 20 nm; however, such approaches require the device under test to be functionalised with the sensing material \cite{Cheng2020}. Alternatively, optical fibre probes offer an attractive alternative for thermal mapping due to their compact form factor, remote interrogation capability and compatibility with confined environments. Although compact fibre-tip Fabry-P\'erot thermometers have demonstrated excellent temperature resolution and rapid response, their bulk cavity modes provide comparatively weak spatial localisation of the optical sensing volume \cite{Liu2015}. Strongly localised optical sensing has been demonstrated using photonic crystal cavities integrated directly onto optical fibre facets \cite{Wang2012}. High-Q/V nanocavity designs provide further confinement of the optical mode while retaining direct fibre-coupled interrogation \cite{Hendriks2024}, with the temperature-dependent cavity response also demonstrated for fibre-tip temperature sensing \cite{CanoVelazquez2023}.

Multi-core optical fibres provide a route to scaling fibre-tip photonic sensors by providing multiple independently addressable optical channels within a single fibre cladding, enabling spatial multiplexing while maintaining a compact probe geometry. Photonic crystal cavities have been integrated onto individual cores of multi-core fibres for simultaneous multi-parameter sensing, including measurement of temperature and solution concentration \cite{FioreMuliCore2025}. However, these devices remain directly supported by the fibre facet, limiting the optical confinement and Q-factor of the integrated cavities. Preserving the high optical quality factors associated with suspended nanophotonic resonators, while simultaneously achieving spatial multiplexing across multiple fibre cores, provides a route towards parallel sampling of local thermal fields through a single fibre interface.

In this work, we demonstrate a fibre-tip integration architecture that preserves the air-clad geometry of suspended silicon nanophotonic cavities while enabling direct optical interrogation through the fibre.  The inclusion of the spacer allows for high refractive index optical confinement of the mode in the silicon PhCCs in-situ on the fibre, retaining the native device Q-factors in the $10^5$ range.  The high precision transfer print integration allows for the alignment of the micron-scale PhCC with the fibre core, allowing for direct optical interrogation through the fibre.  Using our custom transfer print system we show in-situ measurement of cavity resonances in both reflection and transmission during the print process ensuring good optical coupling to the semiconductor devices.  Four individual devices are integrated onto a single multi-core fibre-tip on a pitch of $50\,\mu m$ with each PhCC pre-selected to exhibit spectrally separated resonances.  Bulk temperature sensing measurements demonstrate device sensitivity of $98\,pm/K$. The small footprint of the PhCC devices enables spatial mapping of thermal fields, with an effective lateral resolution of approximately 5–10 µm and resolvable temperature variations for vertical displacement increments as small as 1 µm, demonstrated using a scanning probe geometry.  Finally, multi-point sensing on a single multi-core fibre is demonstrated with high spatial precision.

\begin{figure}[htb]
	\centering
	\includegraphics[width=\linewidth]{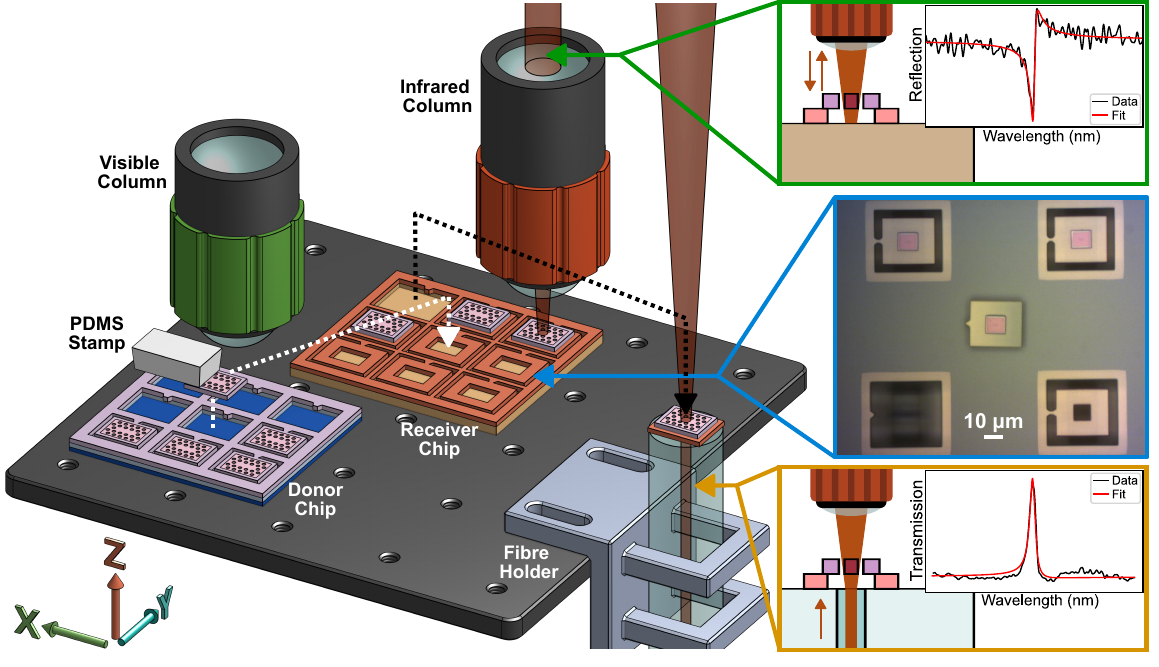}
	\caption{\textbf{Overview of complete printing process.} Integration process including device selection, printing onto scaffold structure, characterisation, integration onto fibre and validation.}
    \label{fig.1}
\end{figure}



\section*{Integration of PhCC onto optical fibre-tip}

 In order to preserve the high refractive index contrast for both upper and lower cladding of the silicon PhCC, the device needs to be integrated onto the fibre-tip in a suspended geometry, as previously achieved in on-chip examples \cite{Bommer2025}.  This integration was achieved using transfer-print-based mechanical assembly.  This technique uses a soft polymer stamp to make contact with the suspended semiconductor membranes on their native substrate and break sacrificial mechanical contacts to leave the device attached to the stamp \cite{Carlson2012TransferPrinting}.  High-accuracy translation stages and computer vision techniques are then used to align the device to the receiver substrate, where it is brought into contact with the target location and the stamp removed, leaving the device attached to the desired substrate.  Full details of this method have been presented in reference \cite{Guilhabert2023AdvancedTransferPrinting}.
 
 In planar chip geometries, standard lithography, deposition and etching techniques can be used to create the necessary support structures for the transferred PhCC membrane on the receiver chip.  In the fibre-tip geometry, this is a more difficult procedure and therefore a mechanical assembly approach was taken for both the PhCC device and the supporting structure.  As shown in the schematic in Fig.\ref{fig.1}, the silicon PhCC membrane suspension was achieved by using an intermediate membrane scaffold as a support.  The scaffold was fabricated using standard lithography and etching processes on an Al$_{0.3}$Ga$_{0.7}$As (230 nm)/Al$_{0.7}$Ga$_{0.3}$As (2 $\mu m$)/GaAs heterostructure, with the 2-$\mu m$-thick Al$_{0.7}$Ga$_{0.3}$As layer forming the suspended membrane.  The membranes were released from the GaAs substrate using a citric acid wet etch of the GaAs substrate.  The released membrane structure had outer dimensions of $25\times30\,\mu m^2$ and an inner opening of $8.5\times9.5\,\mu m^2$, corresponding closely to the photonic crystal cavity pixel size. This scaffold geometry provides $\approx 1\,\mu m$ overlay with each edge of the PhCC membrane pixel.  As detailed in references \cite{Panuski2022FullDOFSLM,Bommer2025}  the PhCCs used in this work were fabricated on $220\,nm$-thick silicon in an L4/3 and an L3 geometry with photonic crystal area of $7\times9\,\mu m^2$ with a 1$\mu$m planar border surrounding which is used as the contact area for printing.  For the single-core fibre an L4/3 cavity geometry was used, and L3 cavities were used for the multi-core fibre demonstration. Membrane-released PhCCs have demonstrated typical Q-factors in the $10^5$ range at resonant wavelengths around $1550\, nm$, on both their native substrate, and on planar, transfer printed suspended geometries \cite{Bommer2025}.
  
\begin{figure}[htb]
	\centering
	\includegraphics[width=0.95\linewidth]{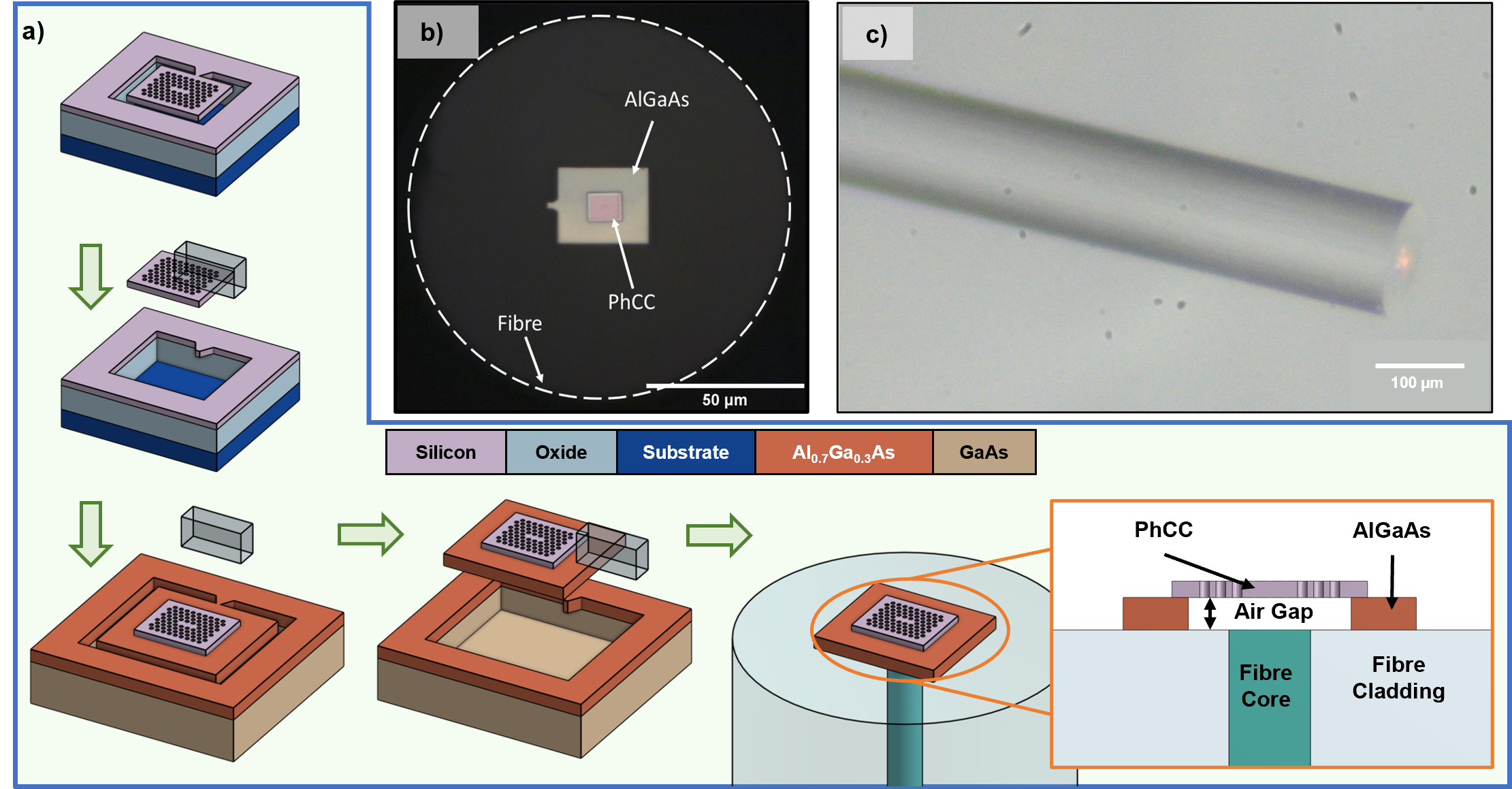}
            
	\caption{\textbf{Schematic view for PhCC transfer print process.} (a) Process flow for the integration of PhCC cavity with AlGaAs scaffold onto fibre-tip. (b) Microscope image of the PhCC on fibre, with fibre outlined for clarity. (c) Oblique angle view of fibre after device integration.}
    \label{fig.2}
\end{figure}

The transfer print integration onto optical fibre was carried out in two stages.  First, the silicon PhCC membrane was transferred from its native substrate onto the already suspended AlGaAs scaffold membrane, as shown in Fig.\ref{fig.2}(a).  The bilayer assembly was then detached from the scaffold's native substrate by using the transfer print stamp to make contact with the scaffold membrane surface, avoiding contact with the PhCC device and following a similar transfer process to stage 1, as shown in Fig.\ref{fig.2}(b).  The assembly was aligned to the core of standard SMF28 fibre using computer vision alignment and aided by coupling of red LED generated light through the fibre core to ensure visibility of the core area in the alignment microscope.  Details of fibre mounting in the transfer printing tool and illuminated core alignment can be found in reference \cite{Guilhabert2023AdvancedTransferPrinting}.

To confirm alignment of the PhCC with the fibre core, the system was optically probed using a swept tunable laser system at the distal end of the fibre.  The reflected signal was collected through a circulator on the injection side and the transmitted signal was simultaneously captured using the IR-sensitive camera on the transfer print system, as detailed in \cite{Bommer2025}, and shown schematically in Fig.\ref{fig.1}.  Measurement of the cavity resonance spectra confirmed a successful print alignment.  By performing this measurement in the transfer print system, any potential rework required can be carried out rapidly and validated without having to move the fibre on and off the system for testing. 

Measured transmission and reflection spectra from an integrated PhCC are presented in Fig.\ref{fig. thermal calibration}(b) and (c), respectively. The cavity resonance of this device is $1573.96\, nm$ and it presents a Q-factor of \num{2.04e5}, corresponding to a linewidth of $7.76\,pm$. The different Fano-type lineshapes measured in transmission and reflection are a common feature of photonic-crystal slab resonances arising from interference between resonant and non-resonant scattering pathways \cite{Blanchard2016FanoBIC,Zhao2016GainEnhancedFano}. Since only the high-gradient region of the resonance is used for wavelength tracking during temperature sensing, the exact asymmetry of the Fano profile is not critical, whilst the narrow linewidth enables high precision wavelength determination. 


\section*{High-precision photonic thermometry}
\begin{figure}
    \centering
    \includegraphics[width=\linewidth]{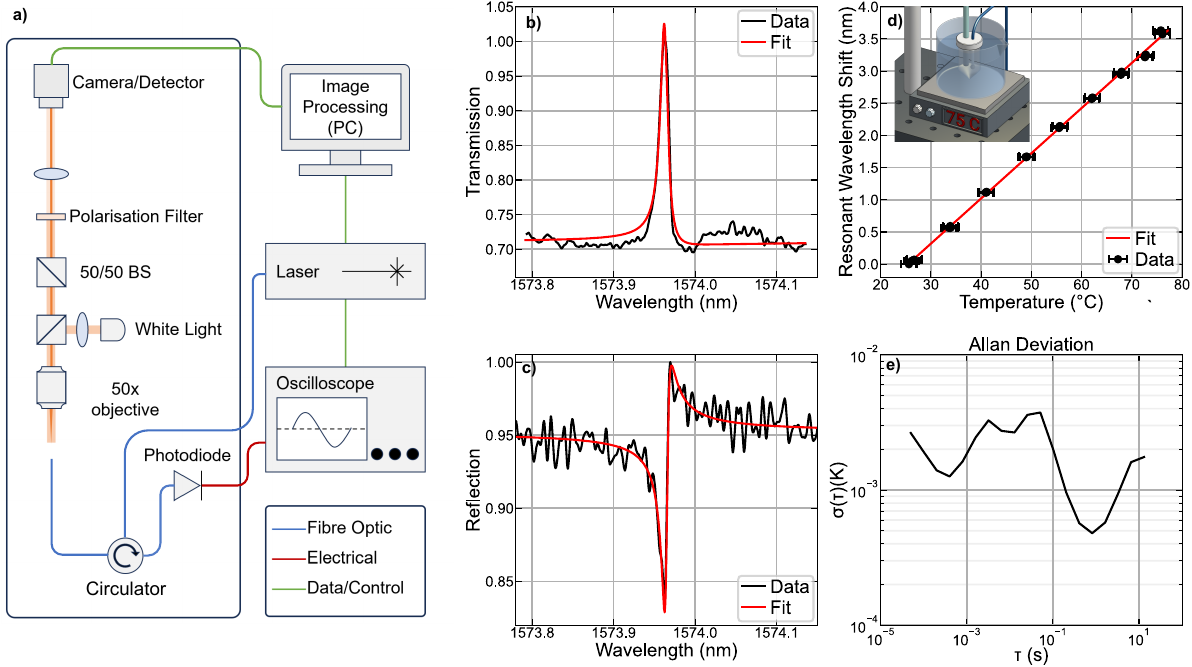}
    \caption{\textbf{Thermal Calibration of cavity on fibre.} (a) Schematic of the optical injection column and fibre optics in-situ in the transfer print tool.  (b) Transmission and (c) Reflection spectra for an in-situ measurement of a suspended photonic crystal cavity device. (d) temperature recorded against the resonance measured with a straight line fit. Inset schematic of the water-bath calibration setup (e) Allan deviation of the fibre-tip device with the laser parked on the high-gradient spectral feature and thermal bath at a $20^oC$ setpoint.}
    \label{fig. thermal calibration}
\end{figure}

The thermal response of the PhCC probe was measured using a water-bath for set-point control.  The fibre probe and a reference thermocouple were mounted inside of a glass Eppendorf tube which was submerged in the water-bath, as shown in the inset schematic of Fig.\ref{fig. thermal calibration}(d). The temperature of the water-bath was increased in incremental steps and allowed to stabilise before a laser sweep was taken. The resonant wavelength peak shift as a function of measured temperature is presented in Fig.\ref{fig. thermal calibration}(d), where the horizontal error bars show the manufacturer-specified temperature accuracy of the reference thermocouple \cite{RSPro}.  The resonant wavelength of the device, measured in reflection through the fibre, was defined using the high gradient edge of the Fano lineshape. The derivative of the intensity spectrum was calculated and an automated peak search used to find the maximum gradient point.  In this case the wavelength resolution was limited to the wavelength sampling used in the measurement, $\Delta\lambda=0.02\,$pm.  By using an upsampling of the measured derivative data with a slowly varying curve approximation, this resolution could be improved, but we limit this work to the measured data sampling.

The measurements were fitted using a first-order polynomial, providing a d$\lambda$/dT of $70.1\,pm/K$ with $R^2=0.9989$, corresponding to a root-mean-square error (RMSE) of $0.54\,K$ commensurate with the accuracy of the calibration thermocouple. The wavelength sensitivity of the device is dependent on the optical mode overlap with the semiconductor material and its thermo-optic coefficient. Previous work has shown similar values for InP-based, low Q-factor devices \cite{FioreMuliCore2025,Park2011HighTemperatureFiberTip}. The wavelength sampling interval of $0.02\,pm$ corresponds to an ideal temperature-equivalent wavelength-sampling increment of $0.285\,mK$. This represents a sampling limit rather than an experimentally measured temperature resolution.  The distinction between accuracy and precision of these devices, and optical thermometers in general, is presented in detail in the discussion section.  

In addition to the wavelength dependence on temperature which underpins swept-source measurement of the resonant line for temperature estimation, the stability of the device is also an important factor.  Allan deviation measurements can be taken from the response of the device with the laser source parked on the high-gradient section of its resonant feature \cite{Armani2007LabelFree,Lim2017,Smith2021DiamondThermometry}.  With the laser parked, a time trace of the reflected signal was recorded at a temporal resolution of $50\,\mu s$ over a span of $50\,s$. Fig.\ref{fig. thermal calibration}(e) shows the calculated Allan deviation of the device at a set-point temperature of $20^oC$.  At an integration time of $1\,s$, the temperature-equivalent Allan deviation reaches approximately $0.48\,mK$, providing an experimental measure of the short-term temperature precision of the measurement system.  At longer integration times the deviation increases, which is consistent with the onset of slow drift in the optical interrogation or thermal environment. The minimum therefore identifies a practical optimum averaging timescale for the present measurement system, with sub-mK relative temperature precision achievable without significant degradation from longer-term drift.

To distinguish the short-timescale temperature noise floor from longer-timescale drift, we calculate the power spectral density of the temperature-equivalent fluctuations measured with the laser parked on the cavity resonance slope. The corresponding amplitude spectral density is obtained as $\sqrt{S_T(f)}$, where $S_T(f)$ is the one-sided temperature noise power spectral density. Over the frequency range $5\times10^2-10^4\,Hz$, the spectrum exhibits a noise floor corresponding to a noise-equivalent temperature of $10^{-4}\,\mathrm{K}/\sqrt{\mathrm{Hz}}$.

\subsection*{Spatially resolved thermal measurements}
The second major benefit of using micron-scale PhCC devices as point temperature sensors is the achievable spatial resolution of the thermal field measurements. 

To test this aspect of the device we fabricated thin resistive heater elements on a glass substrate using lithographic definition of $1.5\,\mu m$ wide lines followed by metal lift-off of a Ti/Pd bilayer.  Biasing of these resistive lines produces Joule heating in the metal and a related thermal field around the wire. The heater section of the wire was $260\,\mu m$ in length to produce an approximately cylindrical thermal field profile across the heater mid-point and allow for line scanning of the temperature across one dimension, perpendicular to the heater line axis. 

Before scanning using the PhCC fibre probe, a thermal image of the heater was taken using a FLIR SC7000 series camera as a qualitative confirmation of the temperature profile across the chip. Fig.\ref{fig:thermal measurement}(a) shows the thermal image taken of the wire used throughout this work, at a bias of $3.5\, V$. From this image, a line profile going through the centre of the wire was extracted and is plotted in Fig.\ref{fig:thermal measurement}(b), showing the expected approximately logarithmic decay of the temperature with increasing displacement from the wire.

\subsubsection*{Thermal response of the fibre-tip probe}

The micro-assembled fibre-tip probe comprises the silicon PhCC sensor, the AlGaAs scaffold and the $125\,\mu m$ SMF28 fibre facet itself.  This mechanical structure will interact with the local thermal field and the measured temperature at the PhCC will take into account the thermal conductivities of the fibre, scaffold and silicon devices which will sample varying spatial sections of the local thermal field generated by the heater wire.  To allow comparison of the measured temperature data from the probe head with the thermal field generated by the wire, we used a steady-state, semi-empirical thermal model of the system including these effects.  Full details of this model are presented in the appendix.  The free parameters of the model to allow fitting to the experimental data are: the temperature scaling factor $\Delta T$ which includes the thermal dissipation of the heater wire and local thermal conductivity of the environment; the thermal spreading length $L$ which includes the effects of substrate thermal conductivity, boundary conditions between the heater, glass substrate and environment and thermal diffusion; and $\eta$, a kernel mixing coefficient, balancing the effects of the fibre and semiconductor thermal spreading across the different length scales of these elements. 

\subsubsection*{Single-Core Fibre Temperature Scanning Results}

\begin{figure}
    \centering
    \includegraphics[width=\linewidth]{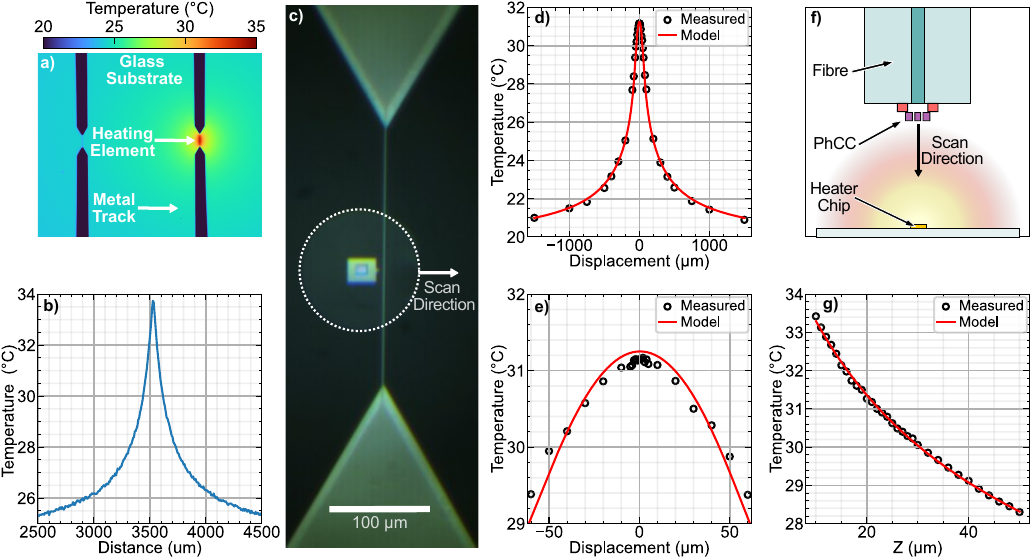}
    \caption{\textbf{Thermal measurement with cavity on fibre.} (a) Thermal camera image of the heater chip. (b) Line profile through the centre of the heated wire depicting the heat diffusion. (c) Microscope image of the fibre probe taken through the transparent sample substrate, including a wire heater element. The scan direction of the fibre probe is indicated on the image (d) Measured and modelled temperature plotted against the horizontal fibre displacement with respect to the wire. (e) The zoomed centre section of the scan from (d), showing local translation across the heater wire region. (f) Schematic of vertical measurements with scan direction indicated. (g) The measured and modelled temperature plotted against the vertical displacement of the fibre with respect to the wire.}
    \label{fig:thermal measurement}
\end{figure}

The spatially resolved temperature measurements were carried out on the transfer print system to make use of the high-accuracy translation stages and existing fibre mount.  The heater wire on a glass substrate was mounted in the tool in place of the pick-up head allowing for imaging through the substrate with the microscope system.  The fibre probe was mounted on the translation stage jig, in the same manner as for the transfer printing operations, with the probe head facing the heater sample, as shown in the optical microscope image in Fig.\ref{fig:thermal measurement}(c).  The fibre was brought into proximity to the heater wire substrate at a stand-off distance of $\approx 15\,\mu m$ to avoid potential mechanical contact across the few mm lateral scan range. The system was tested at its extreme positions for planarity of the scan motion, using the depth of field of the microscope image of the fibre head as a gauge. The accuracy of this depth of field method should be in the $\mu m$ range.  
  
The heater wire was biased at a voltage of $3.5\,V$ and a series of PhCC spectral measurements were taken at $x-$axis sampling points.  The spatial density of sampling points was increased in close proximity to the heater central location.  Fig.\ref{fig:thermal measurement}(d) shows the measured temperature values alongside the thermal model, with fitting parameters $\Delta T$, $L$ and $\eta$ as described in the appendix.

The decay of the measured thermal field at large displacements follows the logarithmic decay form as expected, tending towards the background environmental temperature.  As shown in Fig.\ref{fig:thermal measurement}(e)  the form of the measured temperature curve deviates significantly from the raw thermal field model at small displacements.  This deviation, as discussed in detail in the appendix, is due to the heat spreading effects of the fibre probe itself and the local substrate and air environment. For this data fitting $\Delta T=3.626\,K$, $L=677\mu m$ and $\eta=0$, meaning that the broad spatial sampling of the fibre dominates the curve form with little contribution to the fitted curve from the more local semiconductor sampling area.  The effective thermal integration of the fibre-probe head area results clearly in  spatial broadening of the measured temperature profile around the heater area.  Over a range of $\approx \pm 5\,\mu m$ displacement from the central heater location the temperature field measurements are relatively consistent, providing a lower limit to the imaging of features to within this range.   Nevertheless, even with these spatial sampling effects, the probe shows clear temperature variations with spatial sampling of $10\,\mu m$, and temperature differences of $<100\,mK$.

In addition to the lateral displacement scan, a vertical scan was measured, with the probe positioned directly above the heater line, as shown in Fig. \ref{fig:thermal measurement}(f).  Fig.\ref{fig:thermal measurement}(g) shows the z-scan measurement, with decreasing temperature for increasing displacement as expected.  The z-scan was carried out in $1\,\mu m$ displacement steps between 10 and 30 µm and then in 2 µm steps to 50 µm.  Over this range the differential temperature difference between z-scan sample points is in the $80-300\,mK$ range and is clearly resolved by the probe.  For this data fitting $\Delta T=3.76\,K$, $L=677\mu m$ and $\eta=1$, meaning that the invariant fibre position across the $z-$scan provides a slowly varying contribution, with the small local field sampling of the semiconductor probe dominating across this field profile, with other parameters consistent with the lateral scan as expected. Since the lateral probe position is invariant, the spatial integration effect of the probe is less pronounced as a function of vertical displacement, allowing temperature variations to be resolved for displacement increments as small as $1\,\mu m$, compared with an effective lateral spatial resolution of approximately $5–10\,\mu m$.

\subsubsection*{Multi-Core Fibre Probe}

\begin{figure}[t]
		\centering
		\includegraphics[width=0.9\linewidth]{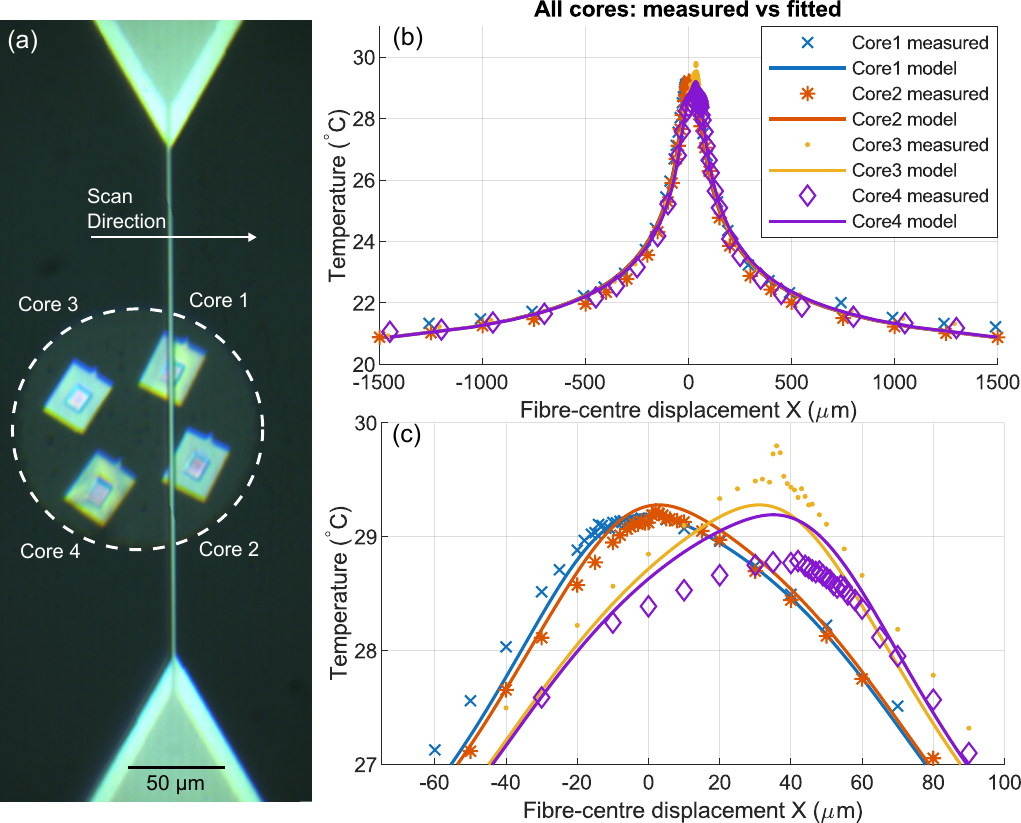}
		\caption{\textbf{Multicore cavity on fibre measurement.} (a) An annotated microscope image of the multi-core fibre imaged through the heated wire substrate, including the direction of the scan. (b) The modelled and measured temperature for each core plotted against the horizontal displacement of the fibre with respect to the wire. (c) The zoomed central region around the wire location of the plot in (b) showing the individual peak locations and translational asymmetry of the individual temperature probe curves.}
            \label{fig.8}
	\end{figure}

The compact footprint of the PhCC membrane sensor assembly allows for the integration of multiple individual devices on multi-core fibre-tips, enabling spatially dense sampling of a thermal field via parallel measurements of independent devices.  To demonstrate this, a multi-core fibre with four individual cores arranged on a $50\,\mu m$ square grid was used as a receiver for individual PhCC-on-scaffold assemblies.  To further improve the sensitivity of the PhCC devices an L3 cavity geometry was used in place of the L4/3 geometry used in the single-core case.  The L3 PhCC cavity design provides a higher semiconductor-to-hole ratio in the optical mode area, increasing the optical mode overlap with thermo-optic material and hence the sensitivity.  Temperature calibration across the four devices produced a consistent average sensitivity of $98\,pm/K$.  Calibration curves for all four cores and the L4/3 PhCC cavity design in the single-core case are presented in the appendix. Using the same transfer print integration techniques as discussed previously, the four PhCCs with unique resonant wavelengths were selected and printed onto each core of the fibre, the tip of which can be seen in Fig.\ref{fig.8}(a), with the fibre-tip in close proximity to the heater wire chip before the thermal measurements were taken.  The square grid of the sensor heads was rotated relative to the axis of the heater to allow each PhCC sensor to meet the heater line at different displacement values. The rotation angle of the fibre core and the spacing between each sensing element was measured from the calibrated microscope image and used as inputs to a modified thermal model.  Importantly, each sensor core is asymmetrically placed with respect to the fibre facet centre, creating an asymmetry in the thermal spreading of the fibre with respect to displacement relative to the heater line.  Simply, the thermal spreading should show up as a slower decay in the direction of travel passing the fibre centre to the opposite boundary than between the semiconductor sensor and the closest fibre boundary.

The measurement method used in the single-core fibre case was repeated for the multi-core fibre probe, measuring each PhCC separately, the results of which are shown in Fig.\ref{fig.8}(b). Again, at large displacement ranges the four independent sensors converge to the logarithmic decay curve, and the environmental temperature, as expected.  The small displacement range characteristic for the multiple individual probes is shown in Fig.\ref{fig.8}(c).  

The displacement axis is defined relative to the overlap point of PhCC1 with the heater line, as measured by microscope image inspection.  As expected there is a notable asymmetry in the measured temperature as a function of displacement, with the temperature gradient higher on the displacement range between the sensor head and closest fibre edge (i.e. the leading edge), with a slower decay towards the fibre centre and opposite boundary edge.  Again, the $\approx5-10\,\mu m$ spatial resolution of the technique in the lateral direction is apparent and consistent with the single-core case.  The four cores were fitted to the thermal model as before, with global fitting parameters of $\Delta T=2.90\,K$, $L=677\mu m$ and $\eta=0.23$.  The $\eta$ value is larger than that of the single-core lateral scan as the asymmetric position of the sensor cores requires consideration of both semiconductor and fibre sampling windows to fit to the asymmetric temperature measurement curve.   

Fig. \ref{fig.8}(c) shows the measured results for all four PhCC sensor heads in close proximity to the heater line.  As expected, PhCC1 and PhCC2 show asymmetry with higher gradient on the negative displacement side of the curve, while PhCC3 and PhCC4 show higher gradient on the positive displacement side, matching their location in proximity to the trailing edge of the fibre core.  It can be further noted that although all PhCC sensor devices exhibit relative precision in the $<100\,mK$ range, there is a spread of the maximum measured temperature across the heaters in the few hundreds of mK range, commensurate with the accuracy dependence on the thermocouple readings for each individual calibration curve.   

By extracting the individual PhCC device locations from the model at coincidence with the heater line, these can be compared with the positions measured via the optical microscope image as summarised in Table \ref{tab:sensor_data}.
\begin{table}[htbp]

    \centering
    \caption{Comparison of measured and image-based displacement.}
        \label{tab:sensor_data}
    \begin{tabular}{ccc}
        \toprule
        \textbf{Sensor head} & $\mathbf{\Delta x (\mu m)}$ \textbf{(Image Measurement)} & $\mathbf{\Delta x (\mu m)}$ \textbf{(Thermal Measurement)} \\
        \midrule
        PhCC1 & 0 & 0 \\
        PhCC2 & 11.7 & 6.6 \\
        PhCC3 & 50.2 & 49.8 \\
        PhCC4 & 59.7 & 56.3 \\
        \bottomrule
    \end{tabular}
\end{table}
The thermally inferred positions agree with the image-derived positions to within the estimated lateral spatial resolution of the probe as described by the single core test case.

\section*{Discussion}\label{sec3}

As with other photonic thermometry approaches, it is important to distinguish between the accuracy and the precision of the measurement, and to identify the factors that determine each. Before considering the intrinsic performance of the photonic device itself, it should first be recognised that the temperature measurement reported here is a secondary thermometry method. In common with the majority of optical thermometers, the device requires calibration against an independent temperature reference before deployment. Consequently, the absolute accuracy of the system is ultimately limited by the accuracy and traceability of the reference thermometer used during calibration.

In this work, a compact thermocouple was used as the primary temperature reference. The uncertainty associated with this device establishes a global uncertainty in the measured temperature scale and therefore limits the achievable absolute accuracy of the photonic thermometer. This effect is evident in the multi-core fibre measurements, where independently calibrated devices exhibit a spread in the maximum measured temperature of a few hundred mK, comparable to the uncertainty associated with the calibration process. Such offsets do not arise from the photonic sensor itself, but rather from the propagation of calibration uncertainty through the measurement chain. Although this calibration accuracy should be improved through the use of higher-accuracy traceable temperature references, it is important to note that this limitation is largely independent of the temperature resolution achievable by the photonic measurement system.

Having established the role of the external calibration reference, the precision of the photonic thermometer can be considered separately. The first parameter governing this precision is the temperature sensitivity of the cavity resonance. This sensitivity is determined primarily by the thermo-optic coefficient of the material system and the overlap of the optical mode with that material. For semiconductor photonic thermometers, values on the order of $10^2\, pm/K$ are commonly reported, and the measured sensitivity of approximately $70-98\, pm/K$ is consistent with this range. Larger sensitivities generate larger wavelength shifts for a given temperature change and therefore reduce the uncertainty associated with temperature extraction.

The second parameter governing measurement precision is the ability to resolve small wavelength shifts of the optical resonance. Although the absolute temperature accuracy is ultimately determined by the calibration procedure, the intrinsic performance of the photonic thermometer is governed by the optical properties of the cavity itself. A significant advantage of the present approach is that the suspended cavity geometry is retained following fibre integration, allowing cavity Q-factors exceeding $2\times 10^5$ to be maintained on the fibre-tip. This is substantially higher than values typically reported for directly attached fibre-tip photonic crystal cavity devices, where optical confinement is limited by the proximity of the silica substrate. By preserving an air-clad geometry above and below the cavity, the transfer printed architecture maintains cavity linewidths and resonance characteristics close to those of the native suspended devices, while simultaneously enabling direct optical interrogation through the optical fibre.

In resonant photonic thermometers the device precision depends strongly on the linewidth of the measured spectral feature. Previous work has demonstrated temperature resolutions approaching $10^{-2}\, K$ using resonant features with linewidths in the nanometre range through appropriate curve fitting procedures. As the resonance linewidth becomes narrower, however, the wavelength of the resonance can be determined with increasingly high precision for a given measurement signal-to-noise ratio. The suspended cavity geometry employed here enables cavity Q-factors exceeding $2\times 10^5$ after fibre integration, producing resonance linewidths substantially narrower than those typically reported for fibre-tip photonic crystal cavity devices. These narrow resonances provide a steep spectral response that enables precise wavelength tracking and therefore improved temperature resolution.

In the present system, the minimum Allan deviation indicates that further improvements in cavity Q-factor alone would provide diminishing returns without corresponding improvements in optical interrogation stability. More generally, however, increasing the cavity Q-factor cannot improve temperature precision indefinitely. In high-Q/V nanophotonic cavities, thermodynamic temperature fluctuations produce thermo-refractive resonance-frequency noise that ultimately establishes a fundamental stability limit \cite{Panuski2020}. The measurements reported here remain above this thermodynamic regime, but preservation of the high-Q-factor, small-mode-volume cavity makes this limit relevant to the ultimate precision attainable using photonic crystal cavity based device architectures.

In addition to temperature precision, the compact dimensions of the photonic crystal cavity provide access to spatially resolved thermal measurements. The lateral and vertical scanning results demonstrate that the fibre-tip probe is capable of resolving temperature differences below $100\,mK$ over displacement scales of a few micrometres. The thermal modelling highlights that the measured temperature is not solely determined by the local thermal field at the cavity location, but also by thermal spreading within the semiconductor membrane assembly and the host fibre itself. As a consequence, the measured thermal profile represents an effective spatial average across the probe structure.

This averaging effect is particularly evident in the lateral scans, where the broad thermal sampling area associated with the fibre facet produces a measurable widening of the temperature profile in the vicinity of the heater wire. The fitted values of $\eta$ indicate that the fibre contribution dominates the spatial response in this geometry, leading to an effective lateral resolution of approximately $5-10\,\mu m$. While this thermal averaging prevents the direct resolution of sub-micrometre features, it nevertheless enables clear mapping of local thermal gradients on dimensions substantially smaller than those accessible using conventional fibre thermometry approaches.

The vertical scan geometry exhibits different behaviour. Since the lateral position of the probe remains fixed relative to the heater, the contribution from thermal spreading within the fibre changes only weakly as a function of vertical displacement. In this case the local sampling area associated with the semiconductor device has a larger influence on the measured response, reflected in the fitted value of $\eta=1$. As a result, temperature variations of $80-300\,mK$ between adjacent measurement positions can be clearly resolved for displacement steps as small as $1\,\mu m$. These measurements demonstrate that the integrated probe can operate not only as a point temperature sensor, but also as a scanning probe for three-dimensional thermal field measurements.

Finally, the transfer-print integration approach provides a natural route towards scaling the sensing platform through multi-core fibre architectures. The dimensions of the suspended photonic crystal cavity assembly are small compared with the core pitch of currently available multi-core fibres, allowing multiple independent sensing elements to be integrated onto a single fibre facet. In the four-core demonstration presented here, each cavity was selected to possess a distinct resonance wavelength, allowing independent optical interrogation while maintaining a single physical probe. This demonstration provides a route to extension to fibres containing larger numbers of cores , subject primarily to the available core pitch and spectral addressing range. Such devices could provide simultaneous spatial sampling of thermal fields through a single optical interface, enabling compact sensor arrays with both spatial and temporal multiplexing capability.

In conclusion, we have demonstrated a transfer-printing approach for integrating suspended nanophotonic devices onto optical fibre-tips while preserving the optical environment required for high-Q-factor operation. The resulting fibre-integrated photonic crystal cavities combine high Q-factor resonances with direct fibre-based optical interrogation, enabling high-precision thermometry and spatially resolved thermal measurements. Extending the approach to multi-core fibres further demonstrates the potential for independently addressable arrays of nanophotonic devices within a single fibre platform. Beyond thermometry, this integration strategy provides a route to deploy suspended nanophotonic structures in environments that are difficult to access with conventional planar photonic systems, opening opportunities for fibre-coupled sensing, spectroscopy and other light–matter interaction technologies.

\section*{Methods}\label{sec4}

\subsection*{Photonic crystal cavity membrane design and release}

The PhCCs were fabricated on a silicon-on-insulator platform with 220nm of silicon and a 2$\mu$m buried oxide layer on silicon substrate. The PhCC is a 7x9$\mu$m rectangle, surrounded by a 1$\mu$m wide planar border. A tapered silicon tether is at the top of the design to keep it attached while an HF wet etch is used to suspend the device. This tether is broken when transfer printing is used to pick up the device.

\subsection*{Scaffold structure fabrication}

The material used for the scaffold structures was a stack of Al$_{0.3}$Ga$_{0.7}$As (230 nm)/Al$_{0.7}$Ga$_{0.3}$As (2 $\mu m$)/GaAs substrate. A layer of silica was deposited using plasma-enhanced chemical vapour deposition (PECVD), and the structures were patterned using direct laser lithography. The sample was then etched using reactive-ion etching (RIE) and inductively coupled plasma (ICP) etching, respectively. It then went through two wet etching processes: BOE to strip the remaining silica and a citric acid undercut etch, which left the samples suspended and removed the top Al$_{0.3}$Ga$_{0.7}$As (230 nm) layer. 

\subsection*{Transfer Print Integration}

The transfer system is a custom-built tool which consists of a 6-axis motion stage sitting below a fixed stamp holder, visible and IR optical columns, as well as control and alignment software. The system setup can be found in more detail in references \cite{Guilhabert2023AdvancedTransferPrinting} and \cite{Bommer2025}. 

The PhCC and AlGaAs samples were mounted on the top of the motion stage while the fibre was mounted onto the side with a custom 3D-printed part. The PDMS stamp was aligned to the PhCC using the visible microscope column and brought into contact. By using a quick release method, the cavity was picked up, aligned to the AlGaAs sample and then printed using a slow retraction method. 

The characterisation measurements were carried out using a Santec swept laser system which was fibre-coupled into a 2-axis galvanometer system. By using a Vis-SWIR InGaAs camera, the injected light was aligned to the on-chip PhCCs, while the reflected light was measured using time-domain sampling of the spot's intensity. 

For printing onto the fibre core, a red LED was coupled into the fibre to illuminate the core. To pick up the stacked structure, the PDMS was brought into contact with the scaffold structure only, and a horizontal shear was used to break the anchor. The full structure was then aligned over the fibre and printed with the same method as mentioned previously. 

\subsection*{Temperature probe measurements}

The water bath comprised a beaker of water on top of a hotplate on the optical bench. To keep the fibre and thermocouple in a dry environment, the Eppendorf tube was held, mostly submerged, in the water by a clamp. The thermocouple was connected to a Thorlabs TC300B Heater and TEC Temperature Controller and fed through a hole in the tube's lid to record the temperature of the environment on a $1\,s$ sampling time. The fibre was held vertically above the bottle using a 3D-printed fibre mount which was attached to a translation stage, allowing for the fibre to be guided into its access hole on the lid. An Agilent swept laser system was fibre-coupled to a circulator in which one arm was coupled to the fibre and the other was coupled directly to the detector to measure the reflected signal.  

For temperature conversion, the recorded temperature was plotted against the measured resonant wavelength and fitted using a first-order polynomial of the form $T=a\lambda + b$, where $a=14.245\,Knm^{-1}$ and $b$ is the fitted intercept. This calibration was then used to convert the measured resonance wavelength to temperature. 

\subsection*{Temperature Stability and Noise-Equivalent Temperature}
The stability and noise-equivalent temperature of the cavity thermometer were evaluated from the same parked-laser time trace. The interrogation laser was positioned on the slope of the cavity resonance, such that fluctuations in the cavity resonance wavelength were converted to measurable optical intensity fluctuations. The measured intensity fluctuations were converted to equivalent wavelength fluctuations using the local slope of the resonance and subsequently to temperature fluctuations using the measured thermo-optic responsivity, $d\lambda/dT$.

The temperature stability was quantified using the Allan deviation, $\sigma_T(\tau)$, as a function of averaging time $\tau$. In addition, the one-sided power spectral density, $S_T(f)$, of the temperature-equivalent time series was calculated, and the corresponding temperature amplitude spectral density was obtained from \begin{equation} \mathrm{ASD}_T(f) = \sqrt{S_T(f)}. \end{equation} The amplitude spectral density therefore has units of $\mathrm{K}/\sqrt{\mathrm{Hz}}$. The noise-equivalent temperature (NET) was determined from the approximately frequency-independent noise floor over the range $5\times10^2-10^4\,Hz$, yielding a value of $\approx10^{-4}\,\mathrm{K}/\sqrt{\mathrm{Hz}}$. The temperature amplitude spectral density is shown in Supplementary Fig.\ref{fig.S5}.

\subsection*{Micro-heater chip fabrication}
For the heater chip, a glass slide of $1\,mm$ thickness was cleaved into a $25\times25\,mm^2$ square. The wire and pad pattern was exposed using direct laser lithography into S1805 photoresist. A thin layer of Ti/Pd was deposited using e-beam metal deposition. A second layer for a thicker metal pad section was created using the same technique. The finished chip was bonded onto a PCB board that had a hole cut out of the middle, which allowed viewing of the sample while it was mounted. The heater wire was biased using a steady-state bench-top voltage supply.

\section*{Author Contributions}
E.A.B.B. fabricated the AlGaAs scaffolds and performed the temperature measurements. E.A.B.B. and S.B. carried out the transfer printing and in-situ optical measurements. C.P. and D.E. designed and fabricated the photonic crystal cavity devices, and B.G. and S.B. adapted the transfer-printing system for fibre handling. E.A.B.B., S.B., J.S. and M.J.S. performed the data analysis. M.J.S. conceived and supervised the study. All authors contributed to the preparation and revision of the manuscript.

\section*{Competing Interests}
The authors declare no competing interests.

\section*{Data availability}
The datasets generated and analysed during this study are available from XX.

\section*{Funding}
Royal Academy of Engineering (Research Chairs and Senior Research Fellowships); Engineering and Physical Sciences Research Council (EP/R03480X/1, EP/V004859/1); Innovate UK (50414).

\section*{Supplementary Note 1: Thermal model of the fibre-tip probe}\label{secA1}

\begin{figure}[htb]
		\centering
		\includegraphics[width=\linewidth]{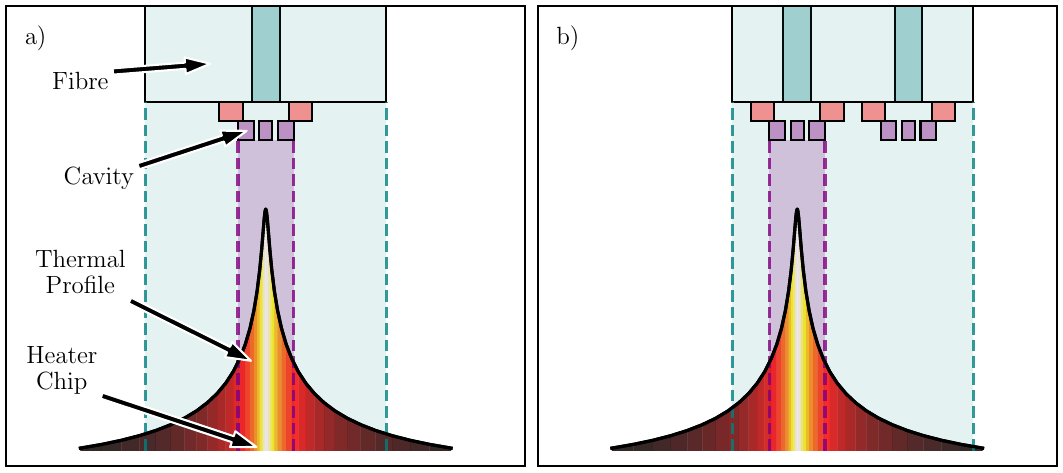}
            
		\caption{\textbf{Thermal Model of Cavity on Fibre sensor.} Schematic of the fibre-probe system showing the effective sampling of the probe areas due to thermal conductivity within the fibre and semiconductor materials.}
        \label{fig.S1}
	\end{figure}

Fig. \ref{fig.S1} shows a schematic of the thermal environment of the probe head, with constant power dissipation from the Joule heating of the wire providing the heat source.

In this model we describe the thermal field generated above the substrate using a logarithmic decay field in one dimension \cite{Carslaw1959ConductionHeat}, i.e. perpendicular to the heater line axis.  This can be written as:
\begin{equation} T_s(x,z) = T_0 + \Delta T \, \ln\!\left( 1+\frac{L} {\sqrt{(x-x_0)^2+z^2}} \right) \end{equation}

where $T(x,z)$ is the local temperature across the $x$ (perpendicular to the heater axis on the substrate plane) and $z$ (vertical displacement axis from the substrate) dimensions.  $T_0$ is the baseline temperature of the surrounding environment, $\Delta T$ is the temperature scaling term, $x_0$ is the position of the heater wire and $L$ is the temperature spreading parameter.  We introduce L as an effective thermal spreading length that approximates the combined effects of substrate thermal conductivity, boundary conditions and thermal diffusion. The parameter governs the transition between near-field and far-field behaviour, accounting for the finite spatial extent of heat spreading around the heater before the temperature field approaches asymptotic decay.  The temperature scaling term $\Delta T$ is proportionately related to the energy dissipated by the heater, per unit length, $q$, as:
\begin{equation} \Delta T \propto \frac{q'}{k_{\mathrm{eff}}} \end{equation}
In this relation $k_{eff}$ is the effective thermal conductivity parameter of the surrounding environment. 

Since the environment of the wire is complex, including material effects, thermal conversion efficiency of the heater, vertical asymmetry of the environment and air-transport effects, we use the effective environmental parameters, $\Delta T$ and $L$ as free fitting parameters when considering experimental data fitting to the thermal field expression.

In addition to the thermal field description, we must also take into account the effective spatial sampling of the probe head itself.  As an example, considering only the silicon PhCC area, the thermal conductivity of silicon is much higher than air, $\approx 148$ vs $\approx 0.026\,W m^{-1}K^{-1}$ respectively \cite{Lide2005CRC}, meaning that even if the local thermal field exhibits a temperature gradient across the dimension of the PhCC device, the effective temperature of the silicon at equilibrium will be an integrated sampling of the whole field across its cross-section, assuming device thickness to be negligible.  The sensed temperature can then be modelled using integration of the local thermal field distribution across the relevant sampling area, represented by an appropriate kernel function.  Incorporating effects of both the fibre and semiconductor sensor areas, the local temperature measured at any point in the x-axis can be modelled as:
\begin{equation} T_m(x,z) = \int_{-\infty}^{\infty} K(\xi)\, T_s(x+\xi,z) \, d\xi \end{equation}
recalling that $T_s$ is the local thermal field generated in free space by the heater line.  $K(\xi)$ is a Kernel function associated with the thermal effects of the semiconductor sensor area and the fibre facet area.  The model provides a means of assessing how the geometry of the fibre-tip sensor determines the spatial temperature response measured as the probe is scanned through a localised thermal field.  The Kernel function incorporates effects from both the fibre and semiconductor elements such that:
\begin{equation} K(\xi)= \eta K_{\mathrm{sensor}}(\xi) + (1-\eta)K_{\mathrm{fibre}}(\xi) \end{equation}
where $\eta$ is a kernel mixing coefficient that weights the relative contributions of thermal spreading associated with the fibre and semiconductor dimensions. Accordingly, $\eta$ is treated as a geometry-dependent phenomenological fitting parameter rather than an intrinsic thermal property of the probe.  For simplicity in this model we assume that the full semiconductor assembly of AlGaAs and silicon can be treated as a uniform thermal object with dimensions matching the AlGaAs scaffold area.  Given the one-dimensional approximation used for the thermal field, the semiconductor area integration can be considered as a simple 1D integration over a line section matching the dimension of the scaffold, where $a_x$ is the length of the scaffold in the x-direction:
\begin{equation} K_{\mathrm{sensor}}(\xi) = \begin{cases} \dfrac{1}{a_x}, & |\xi| \le \dfrac{a_x}{2} \\[8pt] 0, & |\xi| > \dfrac{a_x}{2} \end{cases} \end{equation}
For the fibre kernel, the changing effect of the fibre cross-sectional dimension parallel to the heater axis needs to be taken into account, and so $K_{fibre}(\xi)$ can be written as:
\begin{equation} K_{\mathrm{fibre}}(\xi) = \begin{cases} \dfrac{2\sqrt{R_f^2-\xi^2}} {\pi R_f^2}, & |\xi|\le R_f \\[10pt] 0, & |\xi|>R_f \end{cases} \end{equation}
where the numerator is the chord length of the fibre facet sampled at displacement $\xi$ from the centre, and the expression is normalised by the fibre-facet area in the denominator.

\begin{figure}[htb]
		\centering
		\includegraphics[width=0.65\textwidth]{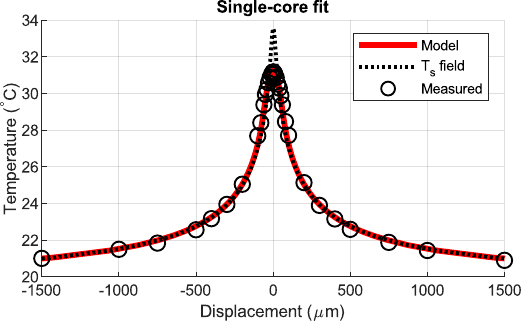}
            
		\caption{\textbf{Temperature versus displacement.} Measured and modelled temperature plotted against the displacement of the single-core fibre with respect to the wire.}
            \label{fig.S2}
	\end{figure}

Fig.\ref{fig.S2} shows the modelled thermal field, $T_s$, the modelled measurement profile, $T_m$, and the measured data ,$T_{meas}$, for a $125\,\mu m$ fibre diameter probe, with a centrally located optical core and a scaffold dimension of $25\,\mu m$ in the $x-$direction and a vertical displacement of the fibre probe tip of $15\,\mu m$ in the $z-$direction.  The fitting parameters were extracted as $\Delta T=3.626 K$, $L=677 \mu m$ and $\eta=0$.

\section*{Supplementary Note 2: Thermometer calibration}\label{secA2}

\begin{figure}[htb]
		\centering
		\includegraphics[width=0.65\textwidth]{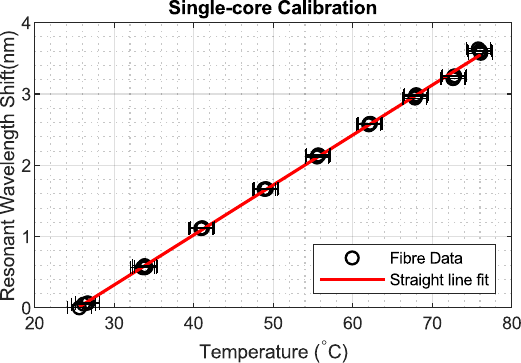}
            
		\caption{\textbf{Single core resonance shift versus temperature.} The resonant wavelength shift plotted against the temperature measured with the thermocouple and its straight-line fit.}
            \label{fig.S3}
	\end{figure}

\begin{figure}[htb]
		\centering
		\includegraphics[width=0.65\textwidth]{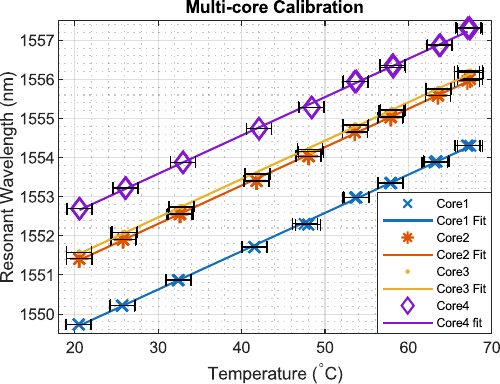}
            
		\caption{\textbf{Multi core resonance shift versus temperature.}The resonant wavelength plotted against the temperature measured from the thermocouple for each core in the multi-core fibre, along with their straight-line fit.}
            \label{fig.S4}
	\end{figure}
    
Fig.\ref{fig.S4} shows the calibration curves measured for each of the four independently integrated sensor elements. In all cases a linear dependence of resonance wavelength on temperature was observed across the measurement range. The fitted sensitivities were found to be consistent across the four devices, yielding an average value of $98\,pm/K$. The close agreement between the measured calibration responses indicates good repeatability of both the cavity fabrication and transfer-print integration processes. Small variations in resonance wavelength and fitted sensitivity between devices are expected due to fabrication tolerances and uncertainties in the calibration procedure. Nevertheless, all devices exhibit sufficiently similar thermal responses to enable direct comparison of measurements obtained from different sensor heads. 

Table \ref{tab:calib} summarises the fitted calibration parameters for the four-core fibre probe. The spectrally separated resonance wavelengths allow independent interrogation of each cavity while maintaining comparable thermal sensitivity across the fibre facet. 

\begin{table}[h] \centering \caption{Summary of calibration parameters extracted for the four-core fibre probe.} \begin{tabular}{lccc} \hline Sensor & Resonance wavelength (nm) & Sensitivity (pm/K) & $RMSE (K)$ \\ \hline PhCC1 & 1553.842 & 98.1 & 0.327 \\ PhCC2 & 1552.150 & 97.9 & 0.409 \\ PhCC3 & 1555.142 & 98.0 & 0.502 \\ PhCC4 & 1554.018 & 98.1 & 0.446 \\ \hline \end{tabular} 
\label{tab:calib}
\end{table} 

The spread in measured temperatures observed during the thermal mapping experiments is therefore attributed primarily to uncertainties in the calibration process rather than differences in the intrinsic performance of the photonic crystal cavity devices. At the same time, the agreement in fitted sensitivities across the four sensor heads indicates that relative temperature measurements can be carried out with substantially greater precision than implied by the absolute calibration accuracy alone.

\section*{Supplementary Note 3: Temperature Noise Spectral Density}\label{secA3}
\begin{figure}[htb]
		\centering
		\includegraphics[width=0.75\textwidth]{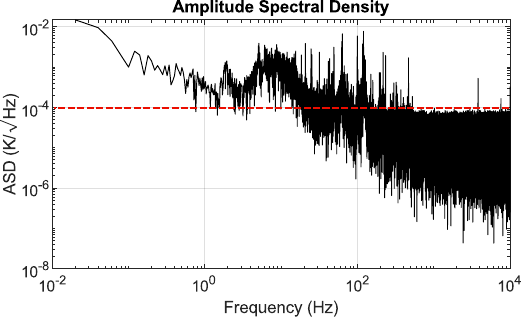}
            	
            \caption{\textbf{Temperature-equivalent amplitude spectral density.} Amplitude spectral density of the temperature fluctuations measured with the interrogation laser positioned on the cavity resonance slope. The dashed line indicates the median noise level between $5\times10^2-10^4\,Hz$, corresponding to a noise-equivalent temperature of $10^{-4}\,\mathrm{K}/\sqrt{\mathrm{Hz}}$.} 
            \label{fig.S5}
    \end{figure}

Fig.\ref{fig.S5} shows the temperature-equivalent amplitude spectral density of the photonic crystal cavity thermometer. At low frequencies, the noise increases with decreasing frequency, consistent with the longer-timescale drift observed in the Allan deviation measurement. At higher frequencies, an approximately frequency-independent region is observed between a few hundred Hz and the kHz range. Within this region, the median noise level is $10^{-4}\,\mathrm{K}/\sqrt{\mathrm{Hz}}$, indicated by the dashed line in Fig.\ref{fig.S5}. We take this value as the noise-equivalent temperature (NET) of the measurement. 

\bibliography{sn-bibliography}

\end{document}